\documentclass{article}
\usepackage{spconf,amsmath,graphicx}
\usepackage{amsfonts,amssymb,booktabs,times,microtype,balance,xcolor,etoolbox}
\NewCommandCopy{\ISBIoriginalcite}{\cite}
\RenewDocumentCommand{\cite}{o m}{%
  \IfNoValueTF{#1}{\textcolor{orange}{\ISBIoriginalcite{#2}}}%
    {\textcolor{orange}{\ISBIoriginalcite[#1]{#2}}}}
\NewCommandCopy{\ISBIoriginalref}{\ref}
\RenewDocumentCommand{\ref}{m}{\textcolor{orange}{\ISBIoriginalref{#1}}}
\NewCommandCopy{\ISBIoriginaleqref}{\eqref}
\RenewDocumentCommand{\eqref}{m}{\textcolor{orange}{\ISBIoriginaleqref{#1}}}

\title{Cyclic Brain Network Gradients in  Epilepsy}
\name{Moo K. Chung$^1$, Klevest Gjini$^2$, Aaron F. Struck$^2$
\thanks{Correspondence: mkchung@wisc.edu. This work was supported by NIH MH133614 and NSF DMS-2010778. NIH R01NS111022 supported the Juvenile Myoclonic Epilepsy Connectome Project.}}
\address{$^1$University of Wisconsin--Madison, $^2$Washington University, St. Louis}
\makeatletter
\patchcmd{\@makecaption}{\vskip 10pt}{\vskip 5pt}{}{}
\makeatother
\begin{document}
\ninept\raggedbottom
\maketitle

\begin{abstract}
Conventional network gradients assign a value to each node to summarize variation in brain connectivity. However, differences between these node values cannot capture circulation around closed loops.
We extend network-gradient analysis with a Hodge-theoretic framework that separates directed lagged interactions into orthogonal gradient and cyclic components. We applied this framework to high-density resting-state electroencephalography (EEG) in juvenile myoclonic epilepsy (JME) and healthy controls. Group-average cyclic interactions showed differences in anterior--posterior organization and frequency-specific cyclic patterns. Cyclic interaction strength and reorientation speed were associated with seizure-related clinical measures. The framework captures cyclic organization beyond scalar network gradients and characterizes both its spatial structure and temporal variation.
\end{abstract}

\begin{keywords}
Network gradient, harmonic flow, directed cyclic interactions, EEG, juvenile myoclonic epilepsy
\end{keywords}
\section{Introduction}
Brain networks can be represented using low-dimensional gradients that summarize broad patterns of variation in connectivity and functional organization. These representations have been used to study cognition and disease \cite{bassett.2017}. For example, the principal cortical gradient captures a transition from primary sensory and motor systems to transmodal association cortex \cite{margulies.2016}. Spectral approaches similarly characterize large-scale organization using a small set of eigenmodes \cite{atasoy.2016}. Network eigenmodes have identified reproducible structural-connectivity patterns and alterations associated with atypical brain development \cite{wang.2017.eigenmode}. Gradient-based representations can also be compared across neuroimaging modalities and datasets \cite{vosdewael.2020}.

Despite their different constructions, these approaches represent brain organization through scalar functions defined at brain locations. However, gradients derived from scalar functions have zero circulation around every closed loop. Consequently, conventional scalar gradients cannot directly represent cyclic interactions in a brain network. This limitation is particularly relevant to directed brain networks, where interactions may exhibit both scalar-potential structure and recurrent interactions \cite{chung.2026.ISBI}. Topological data analysis (TDA) provides a natural framework for studying such structure through simplicial complexes, extending graph representations from nodes and edges to higher-order structures \cite{giusti.2016}. Its network-neuroscience applications include higher-order organization \cite{sizemore.2019}. Within this framework, Hodge decomposition separates directed edge signals into gradient and cyclic components, representing scalar-potential differences, local circulation, and global cyclic organization \cite{jiang.2011}. Hodge-theoretic methods are increasingly used to study brain networks. Hodge-Laplacian approaches can characterize higher-order network organization \cite{anand.2023.TMI}, while related work has developed methods for Hodge decomposition in network analysis \cite{anand.2024}. These approaches have been applied to investigate hierarchical structure in directed EEG networks \cite{elyaagoubi.2025} and to model cyclic interaction dynamics in resting-state fMRI \cite{chung.2026.ISBI}.

Juvenile myoclonic epilepsy (JME) provides a clinically relevant setting for examining cyclic brain-network organization. Previous studies have demonstrated altered network organization in JME across multiple imaging modalities. The JME Connectome Project has related imaging and resting-state EEG measures to cognition and disease characteristics \cite{struck.2025.JMECP}. A magnetoencephalography (MEG) study identified altered posterior and sensorimotor connectivity \cite{routley.2020}. These findings point to distributed network alterations in JME, but conventional connectivity analyses do not separate scalar-potential variation from local and global cyclic organization. We address this distinction by decomposing directed high-density EEG interactions into gradient, curl, and harmonic components and comparing their organization between JME and healthy controls.

In this study, we extend network-gradient analysis to capture local and global cyclic interactions in directed resting-state EEG networks using a Hodge-theoretic framework. We compare gradient and cyclic components between JME and healthy controls across EEG frequency bands and relate their strength and mean reorientation speed to seizure course and medication exposure within JME.

\section{Methods}
\subsection{Participants, clinical variables, and directed  interactions}
We analyzed resting-state EEG from 76 participants with JME and 62 healthy controls enrolled in the Juvenile Myoclonic Epilepsy Connectome Project (JMECP). Demographic records covered 60 participants with JME (22 male, 38 female) and 55 controls (25 male, 30 female). In these participants, mean age was $20.25 \pm 3.55$ years in JME (range, 13.3--25.7 years) and $19.37 \pm 3.62$ years in controls (range, 12.1--25.8 years), reported as mean $\pm$ standard deviation. Age- and sex-adjusted analyses included only participants with complete demographic records. Within-JME clinical analyses additionally excluded missing outcome values, yielding 55--60 participants per analysis.

%Clinical outcomes are onset age, epilepsy duration, months since the most recent generalized tonic--clonic (GTC) seizure, medication count, GTC control by medication, abnormal EEG despite medication, valproic-acid exposure, and the recorded myoclonic, absence, and GTC indicators. Recency is transformed as $\log(1+\mathrm{months})$. It measures time since a seizure, not seizure frequency. Constant benzodiazepine exposure cannot be tested. Age and sex are adjustment variables; cognition is outside the scope of this manuscript.

EEG was acquired during eyes-closed rest using a 256-channel system at a sampling rate of 1000~Hz. Acquisition and preprocessing followed the cohort protocol \cite{struck.2025.JMECP}. Preprocessing included average referencing, band-pass filtering at 1--100~Hz, and notch filtering at 60~Hz. Artifact-contaminated segments and bad channels were removed, and excluded channels were subsequently  interpolated. Independent component analysis identified ocular, muscle, and cardiac components for removal. The cleaned signals were low-pass filtered at 50~Hz, downsampled to 250~Hz, and segmented into nonoverlapping 3-s epochs. Epochs exceeding $\pm100~\mu\mathrm{V}$ were rejected. Each participant contributed 40 retained epochs, corresponding to 120~s of EEG.

We analyzed broadband EEG (1--50~Hz) and four frequency bands: delta (1--3~Hz), theta (4--8~Hz), alpha (8--12~Hz), and beta (13--30~Hz). Narrow-band signals were obtained by applying an eighth-order Butterworth band-pass filter forward and backward to each channel within each 3-s epoch, using 1-s reflection padding at both ends. After removing the padding, we retained the central 2~s to reduce boundary effects. Broadband analyses used the same interval, yielding 80~s per participant across 40 epochs. Filtering and temporal comparisons remained within epoch boundaries.

\begin{figure}[!t]
\centering
\includegraphics[width=\columnwidth]{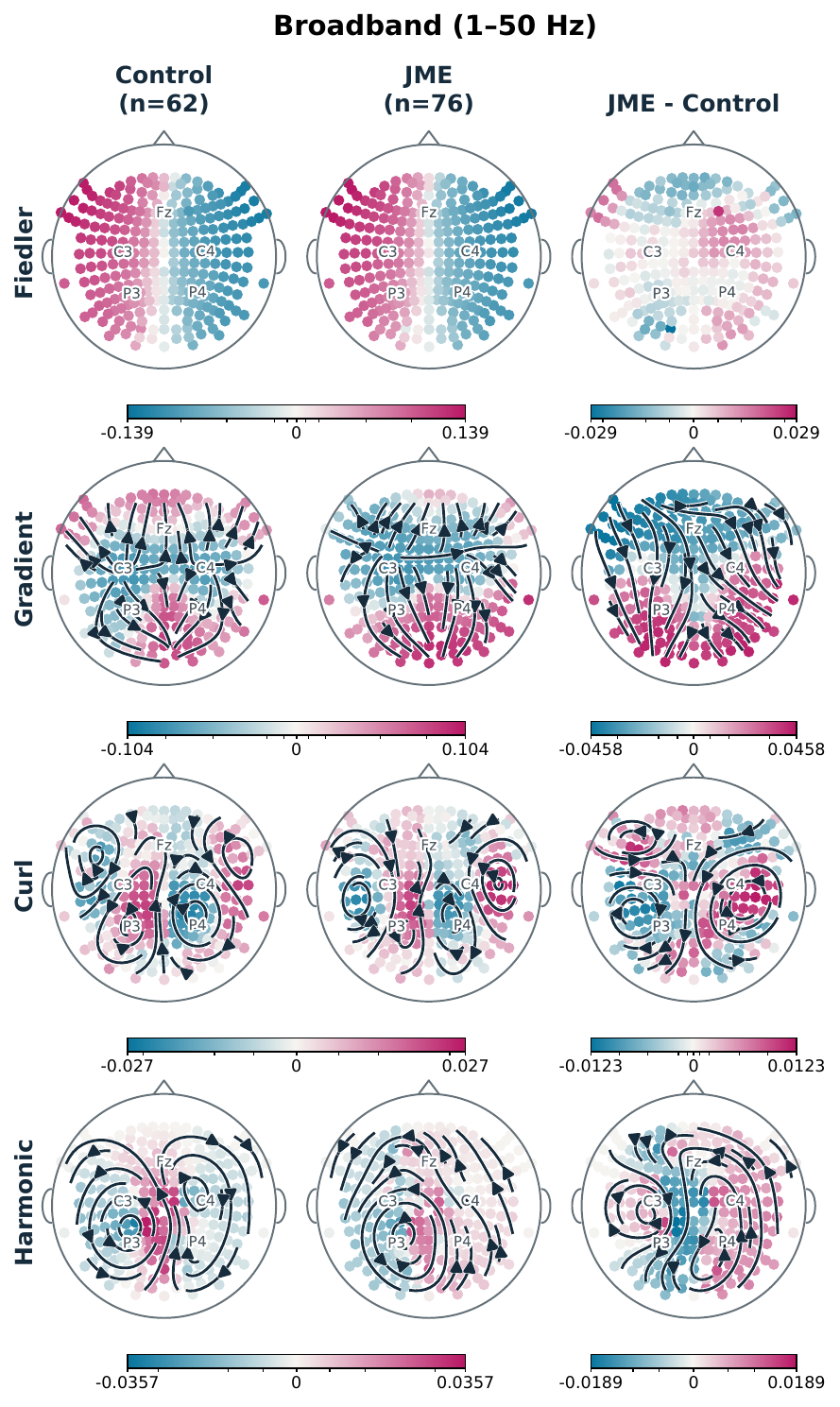}
\caption{Broadband (1--50 Hz) group means for controls ($n=62$) and JME ($n=76$).  Bilateral circulation appears less distinct in the JME harmonic flow, suggesting altered cyclic interactions.}
\label{fig:bb-v7}
\end{figure}

For each participant, frequency band, and epoch, let $z_i(t)$ denote the preprocessed EEG signal at sensor $i$. We assign each edge the fixed reference orientation $i\to j$ for $i<j$ and define its directed interaction as
\begin{equation}
X_{ij}=\operatorname{corr}\{z_i(t),z_j(t+1)\}
       -\operatorname{corr}\{z_j(t),z_i(t+1)\}.
\label{eq:flow}
\end{equation}
At 250~Hz, the one-sample lag is 4~ms. A central 2-s interval contains 500 samples and supplies 499 lagged pairs. A positive value indicates stronger forward than reverse lagged association. It does not establish causal transmission or a propagation velocity. Reversing the reference orientation reverses the edge value, so $X_{ji}=-X_{ij}$. We averaged the edge signals across 40 epochs for each participant and frequency band to obtain the representations used in group maps in Fig. \ref{fig:bb-v7}.

\subsection{Limitation of  existing scalar network gradients}

Let $B_1$ be the node--edge incidence matrix, with $-1$ at each edge's source and $+1$ at its target. For each participant and frequency band, let $X$ denote the epoch-averaged edge signal and define the edge-weight vector $w=|X|$, taking absolute values componentwise. Let $W$ be the symmetric adjacency matrix containing these weights. The subject-level graph Laplacian is
$
L=B_1\operatorname{diag}(w)B_1^\top.
$
With eigenvalues ordered as $0=\lambda_0<\lambda_1\leq\cdots$, the Fiedler vector $v_F$ is the unit eigenvector associated with $\lambda_1$ \cite{chung.2011.hotspots,fiedler.1973}: $Lv_F=\lambda_1v_F.$ As the first nonconstant mode on the connected weighted graph, it provides a scalar network gradient summarizing variation in connectivity across nodes. However, any scalar coordinate $f$, including the Fiedler vector or a combination of eigenmodes, induces edge differences $B_1^\top f$ with zero circulation around every closed loop \cite{jiang.2011}: $\sum_{k=1}^{m}(f_{i_{k+1}}-f_{i_k})=0,$ where $i_{m+1}=i_1.$ We extend the scalar-gradient representation by separating the observed signed edge signal into gradient and cyclic components, following Hodge brain network analysis \cite{anand.2023.TMI, anand.2024}.

\subsection{Cyclic network gradients}
We build a common  simplicial complex from sensor coordinates. Two sensors are connected if either is among the other's six nearest neighbors, and a triangle is filled whenever all three edges are present \cite{giusti.2016}. The complex has 256 nodes, 871 edges, and 787 triangles and is fixed across participants and bands. The edge--triangle incidence matrix $B_2$ records the oriented triangle boundaries. For each edge signal $X$, Hodge decomposition extends the scalar-gradient representation as
\begin{equation}
 X=X_G+X_C+X_H,\qquad X_i=P_iX,
 \quad i\in\{G,C,H\},
 \label{eq:decomp}
\end{equation}
where $P_i$ denotes orthogonal projection onto the corresponding component space \cite{anand.2024}. Because the sensor geometry is fixed, the projections $P_i$ are identical across participants and frequency bands. The gradient component captures scalar-derived variation using $P_G=B_1^\top(B_1B_1^\top)^\dagger B_1$. The curl component captures circulation around filled triangles using $P_C=B_2(B_2^\top B_2)^\dagger B_2^\top$. The harmonic component captures the remaining cyclic interactions using $P_H=I-P_G-P_C$. Here $\dagger$ denotes the Moore--Penrose pseudoinverse \cite{chung.2026.ISBI}. 

The common component spaces allow flows to be averaged across subjects to estimate population mean patterns. We visualize each group-average edge flow $\bar X_i$ as a smoothed planar field, with streamlines defined as integral curves ${\bf r}(\tau)$ satisfying \cite{mcloughlin.2010}:
\begin{equation}
\frac{d{\bf r}(\tau)}{d\tau}=\bar X_i({\bf r}(\tau)),
\label{eq:streamlines}
\end{equation}
where $\tau$ parameterizes the curve.

\subsection{Directional inference}

To compare interaction patterns independently of overall flow strength, we normalize each nonzero component flow $X_i$ as
$
{\bf U}_i=\frac{X_i}{\|X_i\|}.
$
These vectors lie on the unit hypersphere of their component space. Positive rescaling leaves the normalized vector unchanged, whereas reversing the flow moves it to the antipode. Normalization therefore removes overall magnitude while preserving the relative edge pattern and circulation direction. For each component and frequency band, we construct a common reference (flow template) from all $N=115$ participants with complete demographic records (55 controls and 60 JME), giving every participant equal weight:
$\bar{\bf U}_i$. We measure each participant's alignment with the flow template $\bar{\bf U}_i$ using the cosine score
\begingroup
\[
\rho({\bf U}_i,\bar{\bf U}_i)
=\frac{{\bf U}_i^{\top}\bar{\bf U}_i}{\|\bar{\bf U}_i\|},
\]
\endgroup
where $\|{\bf U}_i\|=1$. Larger scores indicate greater similarity to the template pattern. Scores range from $-1$ for opposite directions to $1$ for identical directions. For the Fiedler baseline, ${\bf U}_F$ is the full unit Fiedler vector, with its sign aligned to a fixed geometric reference: the first nonconstant eigenvector of $B_1B_1^\top$. 

\begin{table}[!t]
\centering\normalsize
\setlength{\tabcolsep}{3pt}
\caption{Age/sex-adjusted $p$-values.}
\label{tab:bands-v7}
\begin{tabular}{lrrrr}\toprule
Band & Fiedler & Gradient & Curl & Harmonic\\\midrule
Broadband (1--50 Hz) & 0.9036 & 0.8754 & 0.4563 & 0.0885\\
$\delta$ (1--3 Hz) & 0.1961 & 0.9389 & 0.8817 & 0.8105\\
$\theta$ (4--8 Hz) & 0.3448 & 0.8926 & 0.1077 & \textbf{0.0529}\\
$\alpha$ (8--12 Hz) & 0.5229 & 0.7859 & 0.8978 & \textbf{0.0453}\\
$\beta$ (13--30 Hz) & 0.6332 & 0.1514 & 0.2916 & 0.7220\\
\bottomrule\end{tabular}\end{table}

We then adjust for age and sex using linear regression:
\begingroup
$$
\rho({\bf U}_{i},\bar{\bf U}_i)
=\alpha_i+\beta_i g+\gamma_i\,\mathrm{age}
+\eta_i\,\mathrm{sex}+\varepsilon_{i},
$$
\endgroup
where $g=0$ denotes controls and $g=1$ denotes JME. We test $H_0:\beta_i=0$ using the $t$-statistic. Statistical significance was computed using one million two-sided Freedman--Lane residual permutations \cite{winkler.2014}, accelerated by online transposition updates \cite{chung.2019.transpositions}. We permute intercept--age--sex model residuals, add the fitted nuisance effects, and update the full-model $t$-statistic, holding the template fixed. Each 5,000-transposition block starts from an independent random permutation; bands and representations share permutations.

%[ONLY EDIT FROM HERE; DO NOT EDIT, CHANGE PRIOR TO THIS POINT]

\section{Results}

\begin{figure}[!t]
\centering
\includegraphics[width=\columnwidth]{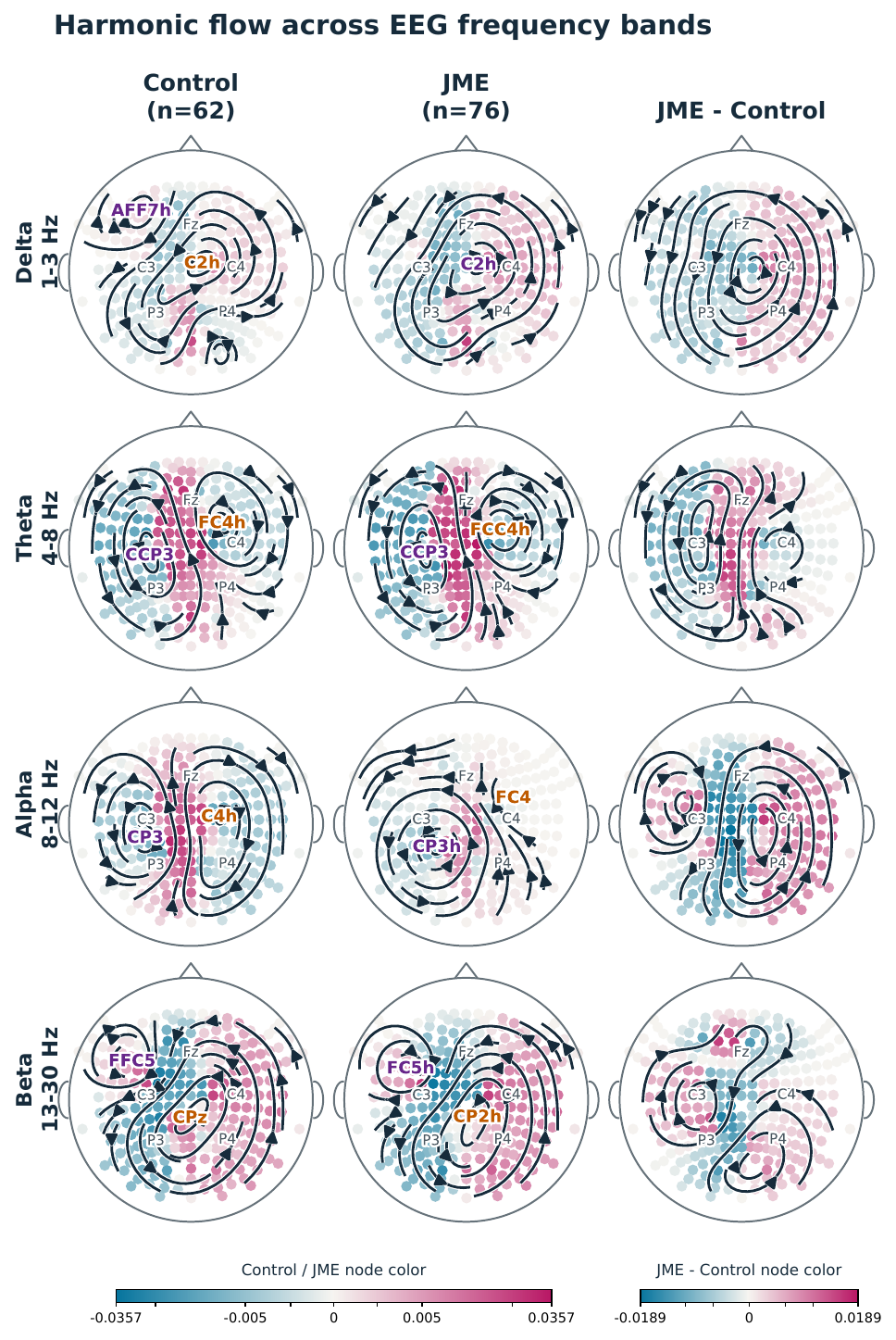}
\caption{Harmonic mean flow in delta, theta, alpha, and beta (rows), with controls, JME, and their difference in columns. Node colors show anterior harmonic flow; streamlines show smoothed directions. Colored sensor names mark estimated rotational centers.}
\label{fig:centers-v7}
\end{figure}

\subsection{Age- and sex-adjusted group differences}

We compared the spatial organization of resting-state EEG interactions between JME and controls. Figure~\ref{fig:bb-v7} displays group averages of the Fiedler vectors and Hodge components. Fiedler maps show similar left--right organization, with arbitrary polarity because both $v_F$ and $-v_F$ are valid Fiedler vectors; these maps do not encode interaction direction. 
Gradient maps show lower anterior and higher posterior values in JME. Bilateral harmonic circulation is more distinct in controls, whereas right-sided circulation is less clearly defined in JME. Broadband harmonic flow does not differ significantly between groups ($p=0.0885$). In alpha, JME participants show lower alignment with the pooled pattern than controls ($t=-2.024$; $p=0.0453$). Theta alignment is higher in JME, although the difference is borderline ($t=1.943$; $p=0.0529$; Table~\ref{tab:bands-v7}). The band-specific maps clarify these spatial differences (Fig.~\ref{fig:centers-v7}). {\it In alpha, controls show symmetric bilateral circulation, whereas JME participants show a left centroparietal loop without a comparable right-sided loop.} Alpha harmonic alignment with the pooled pattern is lower in JME ($p=0.0453$). This asymmetry resembles the lateralized coherence patterns across JME subgroups reported in \cite{struck.2025.JMECP}. Lower alignment can coexist with the increased low-alpha power (6--9~Hz) reported in \cite{shakeshaft.2022}: stronger oscillations need not share the same spatial interaction pattern. Our finding complements studies of altered functional gradients in  epilepsy \cite{meng.2021.gradient, xie.2024.gradient} by characterizing cyclic interactions that scalar node representations cannot directly capture.

\subsection{Interaction strength and speed}

We computed flow strength as the root-mean-square of the unnormalized component flow values across all 871 edges and 40 epochs. Strength measures the overall magnitude of directed interactions within each component. For unit-normalized flows ${\bf U}_i$ and ${\bf U}_i'$ in consecutive windows, we computed flow speed as $\omega_i=\arccos({\bf U}_i^\top{\bf U}_i')/\Delta t$, with $\Delta t=0.1$~s. Mean flow speed averages these rates over successive window pairs within epochs; lower values indicate more stable flow orientation. We used 0.5-s windows within each central 2-s EEG interval.

Table~\ref{tab:harmonic-strength-speed} summarizes age- and sex-adjusted harmonic group comparisons based on residual permutations. In delta (1--3~Hz), JME participants show lower mean speed than controls ($p=0.0304$), indicating slower reorientation of cyclic interactions. In alpha (8--12~Hz), lower harmonic strength in JME ($p=0.0094$) indicates weaker cyclic interactions, complementing previously reported alpha abnormalities \cite{shakeshaft.2022}. In beta (13--30~Hz), higher harmonic strength ($p=0.0047$) and lower mean speed ($p=0.0108$) indicate stronger cyclic interactions that reorient more slowly. These findings extend the characterization of frequency-specific connectivity differences in JME \cite{struck.2025.JMECP} to cyclic interactions. Whereas spectral graph models relate connectome structure to oscillatory patterns across frequencies \cite{raj.2020.spectral}, our analysis characterizes how directed cyclic patterns differ between groups.

\subsection{Clinical associations}
\begin{figure}[!t]
\centering
\includegraphics[width=\columnwidth]{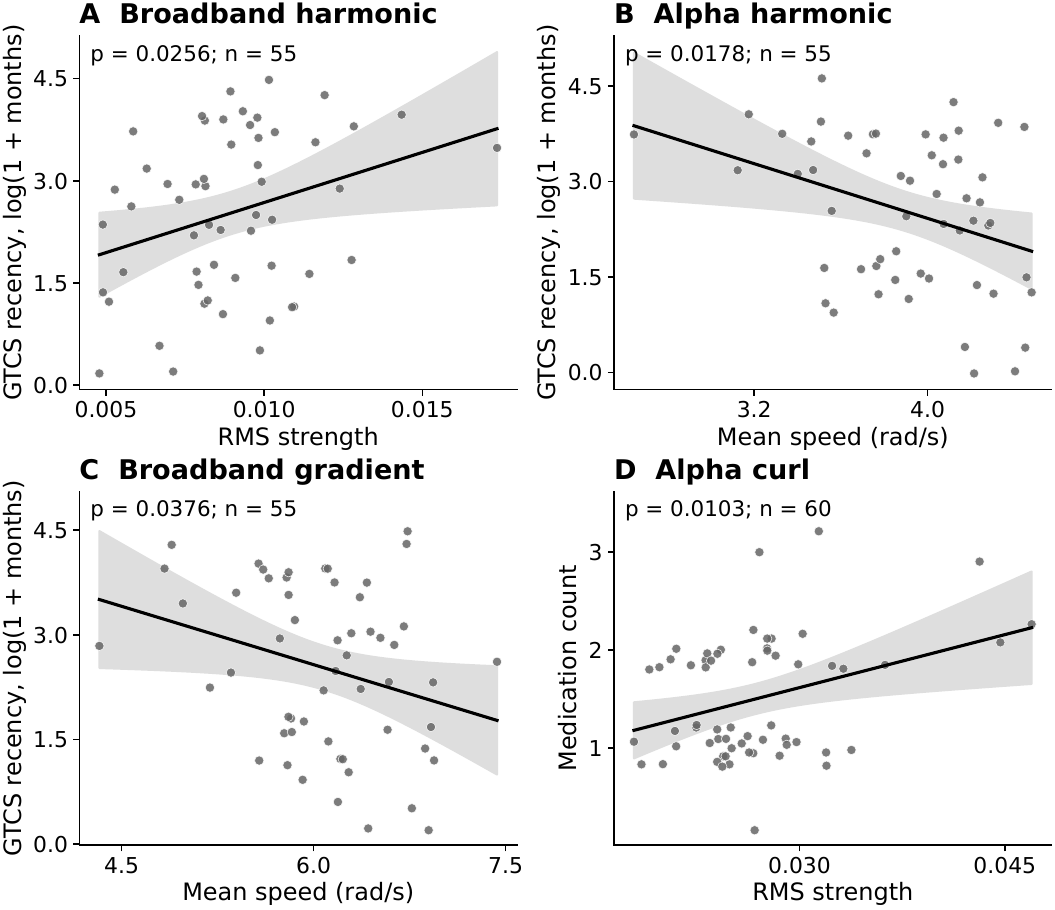}
\caption{Selected clinical associations in JME. Points show age/sex-adjusted outcomes; lines and shading show fitted regressions and pointwise 95\% confidence intervals. All $p$-values use one million residual permutations without multiple-comparison adjustment.}
\label{fig:global-clinical-summary-v12}
\end{figure}

Within JME, we examined associations of flow strength and mean speed with seizure onset age, epilepsy duration, time since the last generalized tonic--clonic seizure (GTCS), and antiseizure medication count \cite{struck.2025.JMECP}. For each component and frequency band, we regressed each clinical measure on strength or mean speed, adjusting for age and sex (55--60 complete cases). GTCS recency was expressed as $\log(1+\mathrm{months})$. We tested feature slopes using $t$-statistics and one million Freedman--Lane residual permutations accelerated by online transposition updates. Figure~\ref{fig:global-clinical-summary-v12} illustrates selected regression relationships.

Table~\ref{tab:global-nominal-v12} reports eight significant results involving cyclic flow. Seizure onset age was not significantly associated with any interaction feature. Longer intervals without GTCS were associated with stronger broadband harmonic flow ($p=0.0256$; Fig.~\ref{fig:global-clinical-summary-v12}A) and slower harmonic reorientation in broadband ($p=0.0197$) and alpha ($p=0.0178$; Fig.~\ref{fig:global-clinical-summary-v12}B). Broadband gradient ($p=0.0376$; Fig.~\ref{fig:global-clinical-summary-v12}C) and curl ($p=0.0408$) also reoriented more slowly. These findings link longer intervals without GTCS to more persistent interaction patterns, complementing reported associations between resting EEG network topology and seizure control in JME \cite{shakeshaft.2022}.

The relationship differed in theta, where longer intervals without GTCS accompanied faster curl reorientation ($p=0.0182$), and longer epilepsy duration accompanied faster harmonic reorientation ($p=0.0488$). Epilepsy duration has also been linked to motor thalamic volumes in JMECP \cite{struck.2025.thalamic} and theta gradients in a high-density EEG preprint on generalized epilepsy \cite{zhang.2025.eeggradients}.

Medication count was associated with stronger curl flow in theta ($p=0.0064$) and alpha ($p=0.0103$; Fig.~\ref{fig:global-clinical-summary-v12}D), linking treatment burden to local cyclic interactions. These associations may reflect medication exposure, the clinical need for additional treatment, or both. They complement reports of differing resting EEG state dynamics between treated and untreated JME \cite{li.2025}.

\begin{table}[!t]
\centering\normalsize
\setlength{\tabcolsep}{3pt}
\caption{Age/sex-adjusted harmonic differences (JME - controls). Mean speed uses 0.5-s windows.}
\label{tab:harmonic-strength-speed}
\begin{tabular}{lrrrr}
\toprule
& \multicolumn{2}{c}{Strength ($10^{-3}$)}
& \multicolumn{2}{c}{Mean speed (rad/s)}\\
\cmidrule(lr){2-3}\cmidrule(lr){4-5}
Band (Hz) & Difference & $p$ & Difference & $p$\\
\midrule
Broadband (1--50)
& $-0.3053$ & 0.5605 & $-0.0206$ & 0.8604\\
$\delta$ (1--3)
& $+0.0293$ & 0.6732 & $-0.0859$ & \textbf{0.0304}\\
$\theta$ (4--8)
& $+0.3247$ & 0.2094 & $+0.0009$ & 0.9782\\
$\alpha$ (8--12)
& $-1.6234$ & \textbf{0.0094} & $+0.0214$ & 0.7500\\
$\beta$ (13--30)
& $+1.3394$ & \textbf{0.0047} & $-0.1176$ & \textbf{0.0108}\\
\bottomrule
\end{tabular}
\end{table}

\begin{table}[!t]
\centering\normalsize
\caption{Clinical associations adjusted for age and sex. $r$: partial correlation.}
\label{tab:global-nominal-v12}
\setlength{\tabcolsep}{2pt}
\begin{tabular}{@{}lllrr@{}}\toprule
Flow & Feature & Clinical & part. corr. $r$ & $p$\\\midrule
\multicolumn{5}{l}{\textit{Broadband}}\\
Gradient & Mean speed & GTCS recency & -0.285 & 0.0376\\
Curl & Mean speed & GTCS recency & -0.281 & 0.0408\\
Harmonic & RMS strength & GTCS recency & +0.307 & 0.0256\\
Harmonic & Mean speed & GTCS recency & -0.321 & 0.0197\\
\addlinespace[2pt]
\multicolumn{5}{l}{\textit{Theta}}\\
Curl & RMS strength & Medications & +0.353 & 0.0064\\
Curl & Mean speed & GTCS recency & +0.322 & 0.0182\\
Harmonic & Mean speed & Duration & +0.272 & 0.0488\\
\addlinespace[2pt]
\multicolumn{5}{l}{\textit{Alpha}}\\
Curl & RMS strength & Medications & +0.333 & 0.0103\\
Harmonic & Mean speed & GTCS recency & -0.326 & 0.0178\\
\bottomrule\end{tabular}
\end{table}
\section{Conclusion}
Cyclic network gradients capture directed interactions beyond scalar node representations. JME showed lower alpha harmonic alignment and strength, higher beta harmonic strength, and slower delta and beta reorientation. Clinical associations were concentrated in cyclic components, linking harmonic dynamics to seizure history and curl strength to medication count.

This framework complements topological inference in epilepsy \cite{chung.2023.NI} and dynamic brain-network analysis \cite{chung.2024.PCB}. Related topological methods quantify cycle counts \cite{chung.2019.cycles} and changes in network topology over time \cite{chung.2024.dynamic}. A related variational framework interprets harmonic flow as persistent cyclic interaction \cite{chung.2026.EMBC}. Flow speed measures pattern reorientation; traveling waves additionally require spatial phase progression and temporal continuity \cite{zhang.2018.waves}.

\nobalance
{\normalsize\setlength{\itemsep}{0pt}
}

\section{Compliance with Ethical Standards}
This study analyzes existing EEG data from the Juvenile Myoclonic Epilepsy Connectome Project (JMECP). The JMECP protocol was approved by the institutional review boards of the University of Wisconsin--Madison and Washington University in St.~Louis. Adults provided written informed consent, and parents or guardians provided written consent for participants younger than 18 years \cite{struck.2026.JMECP.ethics}.

\end{document}